\documentclass[aip,jcp,preprint]{revtex4-1}
\usepackage{threeparttable}
\usepackage[dvips]{graphics}
\usepackage{enumerate}
\usepackage{amsfonts}
\usepackage{amsmath}
\usepackage{amssymb}
\usepackage{amsfonts}
\usepackage{threeparttable}
\usepackage{stmaryrd}
\usepackage{dcolumn}
\usepackage{graphicx}
\usepackage{xcolor}
\usepackage{verbatim}
\usepackage[colorlinks, linkcolor=blue, urlcolor=blue,filecolor=blue, citecolor=blue]{hyperref}
\usepackage{multirow}
\usepackage{booktabs}
\usepackage[version=3]{mhchem}
\usepackage[T1]{fontenc}

\bibpunct{}{}{,}{s}{}{\textsuperscript{,}}  

\begin{document}

\title{Relativistic Equation-of-Motion Coupled-Cluster Theory for Nonadiabatic Coupling Parameters} 

\author{Sen Wang}
\email{swang400@jhu.edu}
\affiliation{Department of Chemistry, The Johns Hopkins University, Baltimore, MD 21218, USA}

\author{Lan Cheng}
\email{lcheng24@jhu.edu}
\affiliation{Department of Chemistry, The Johns Hopkins University, Baltimore, MD 21218, USA}





\begin{abstract}

Analytic evaluation of quasidiabatic coupling constants (QDCCs) and derivative couplings with the exact-two-component equation-of-motion coupled-cluster singles and doubles (X2C-EOM-CCSD) method is reported. The treatments of orbital-relaxation effects in these calculations are discussed in depth.
The present implementation has incorporated the contribution of electron-translation factors to maintain the translational invariance of the computed derivative couplings. 
The orbital-relaxation contributions to the second-quantized operators have been demonstrated to play an essential role in ensuring the orbital invariance of all-electron EOM-CCSD derivative couplings. 
For frozen-core calculations of derivative couplings, the use of both the canonical orbitals and the least-motion orbitals provides accurate results.
In contrast, it is necessary to use least-motion orbitals for calculations of QDCCs. 
The calculations of QDCCs pertinent to direct laser cooling of polyatomic molecules are reported to demonstrate 
the importance of relativistic effects and the usefulness of the implementation presented here. 

\end{abstract}


\maketitle

\section{Introduction}

While most routine quantum-chemical calculations rely on the Born-Oppenheimer approximation,~\cite{1927bornZurAP} 
in which the nuclear motion is treated on a single electronic potential energy surface, 
nonadiabatic coupling between electronic states is essential for describing the chemical dynamics underlying photochemistry, catalysis, and materials science, among other areas.~\cite{1984kouppelMultimodeAicp,2003fedorovSpinorbitIRPC,2004worthBORNOPPENHEIMERARPC,2007levineIsomerizationARPC,2006jasperNonbornoppenheimerACR,Yarkony2012,2012domckeRoleARPC,2012yoneharaFundamentalCR,2012tullyPerspectiveJCP,2015subotnikRequisiteACR,2018curchodInitioCR,2018crespo-oteroRecentCR,2021matsikaElectronicCR}
A recent example illustrating the importance of nonadiabatic coupling is in the study of advanced quantum control for polyatomic molecules, \cite{Isaev16,Kozyryev16,Kozyryev17a,Isaev2017RaOH,Augenbraun20a,Augenbraun20,Mitra20,Ivanov19,Ivanov20,Dickerson21,Vilas22,Zhu22,Lao22,Isaev22,Xia22,Vilas24,Lasner25,Lao26}
where the magnitude of the coupling between electronically excited states plays an important role in determining the number of repumping lasers required for direct laser cooling. \cite{Baum21,zhang21,Lasner22,Zhang23,Frenett24,Zhou25,Wojcik26}

The electronic wave functions in the adiabatic representation are defined as the eigenfunctions of the electronic Schr{\"o}dinger equation. The electronic Hamiltonian is diagonal in the basis of adiabatic electronic states. The adiabatic electronic states are coupled through the nuclear kinetic energy operator, giving rise to derivative couplings that drive transitions between adiabatic states. Therefore, accurate simulations of nonadiabatic dynamics require reliable adiabatic potential energy surfaces together with the corresponding surfaces of derivative couplings.
Early work on calculations of derivative couplings relied on numerical differentiation techniques. \cite{1980cimiragliaEvaluationCP,1980hirschNonadiabaticCP,1983meadElectronicJCP}
The seminal contributions of Yarkony and collaborators laid the foundation for efficient analytical methods to evaluate nonadiabatic derivative couplings at high levels of electronic-structure theory, \cite{Lengsfield84,Lengsfield86,Lischka04,Dallos04} making quantitative simulations of nonadiabatic processes in complex molecular systems practical. Given the adiabatic potential energy surfaces and derivative couplings, one may perform a unitary transformation to minimize the derivative couplings to obtain quasidiabatic states. \cite{Baer75,Mead82,Pacher93,Zhu12,Yarkony19,Choi21} Because derivative couplings diverge at conical intersections, the quasidiabatization schemes relying on adiabatic energies and derivative couplings may become numerically difficult. To mitigate this difficulty, physically motivated quasidiabatization schemes have been developed to construct quasidiabatic states that vary slowly and smoothly along the nuclear coordinates. \cite{Pacher88,Domcke93,Domcke94,Nakamura01,Subotnik08,Meek16} These quasidiabatic representations feature finite and smoothly varying electronic couplings, and are well suited for quantum dynamics calculations.

Coupled-cluster theory \cite{Bartlett07,Crawford00} has been established as a powerful approach to account for electron-correlation contributions to molecular energies and properties. Equation-of-motion coupled-cluster (EOM-CC) methods \cite{Emrich81,Geertsen89,Stanton93a,Nooijen95,Krylov08} and the closely related CC response theories \cite{Monkhorst77,Mukherjee1979,Koch90} provide a versatile framework for describing electronically excited, ionized, and electron-attached states. Because they treat multiple electronic states on the same footing, EOM-CC methods are attractive for nonadiabatic problems. 
Analytic evaluation of EOM-CC singles and doubles (EOM-CCSD) derivative couplings \cite{Tajti09,Faraji18,Kjonstad23,Chatterjee23} based on analytic EOM-CCSD gradient theory \cite{Stanton93b,Stanton94a} has been reported. Furthermore, a quasidiabatization scheme has been developed to enable EOM-CCSD calculations for energies and coupling matrix elements of quasidiabatic states. \cite{Cave14, Cave16} An analytic formulation for EOM-CCSD quasidiabatic linear coupling constants \cite{Ichino09} has also been developed, requiring only modest extensions of the analytic-gradient implementation.

For molecules containing heavy atoms, an accurate description of nonadiabatic processes further requires the inclusion of relativistic effects, \cite{Pyykko88,Dyall07,Autschbach12,Reiher14} which can substantially modify the relevant electronic states and the nonadiabatic couplings.
In this work, we present an implementation for relativistic EOM-CCSD calculations of quasidiabatic coupling constants and derivative couplings within the exact-two-component (X2C) \cite{Dyall97,Kutzelnigg05,Ilias07,Liu09} framework, enabling a rigorous treatment of both scalar-relativistic effects and spin-orbit coupling. The implementation is based on our recent efficient implementation of the X2C-EOM-CCSD method \cite{Asthana19} and its analytic-gradient formulation. \cite{Zhang23a}
We have included the contribution of electron-translation factors (ETFs) \cite{1978thorsonTheoryPRA,1981delosTheoryRMPb,1994erreaCommonJPBAMOP,1998illescasClassicalPRL,2011fatehiAnalyticJCP,2012fatehiDerivativeJPCL,2023athavaleSurfaceJCP} to maintain the translational invariance of the EOM-CCSD derivative couplings. 
Furthermore, we clarify the choice of molecular orbitals for the calculations of quasidiabatic coupling constants, which is of practical importance for efficient calculations of heavy-element systems employing frozen-core and frozen-virtual approximations. We also demonstrate that orbital relaxation in the second-quantized operators is essential to ensure orbital invariance of EOM-CCSD derivative couplings. 

The paper is organized as follows. In Section \ref{sec:theory} we recapitulate the quasidiabatization scheme for the EOM-CCSD method, provide a formulation of translationally consistent EOM-CCSD derivative couplings, and analyze the relation between the quasidiabatic coupling constants and derivative couplings. We also provide an in-depth discussion on the treatment of orbital-relaxation effects in quasidiabatic coupling constants and derivative couplings. The computational results are presented in Section \ref{sec:comp}. Finally, a summary and an outlook are presented in Section \ref{sec:outlook}. 

\section{Theory} \label{sec:theory}

\subsection{Generalities}

The molecular energy $E_k$ and wave function $\psi_{k}$ of a molecular state $k$ are determined by the molecular 
Schr\"odinger equation
\begin{eqnarray}
	\hat{H} (r, R) \psi_{k}(r,R)=E_k\psi_{k}(r,R),
\end{eqnarray}
in which the molecular Hamiltonian $\hat{H}(r, R)$ is the sum of the electronic Hamiltonian $\hat{H}_e (r; R)$ 
and the nuclear kinetic energy operator $\hat{T}_N$.
The molecular wave function
can generally be expanded using the electronic wave functions $\Psi_I (r;R)$ as the basis functions
\begin{eqnarray}
	\psi_k(r,R)=\sum_I \Psi_I (r;R) \Omega_I^{(k)}(R).
\end{eqnarray}
Here $\Psi_I (r;R)$'s represent a set of orthonormal electronic states
and the combination coefficients $\Omega_I^{(k)}(R)$'s depend only on the nuclear coordinates.
The corresponding matrix representation of the molecular Schr\"odinger equation can then be written as
\begin{eqnarray}
	\sum_{J}[\delta_{IJ} \hat{T}_N 
    +
 (T_N)_{IJ}(R)+
 (H_e)_{IJ}(R)]\Omega^{(k)}_{J}(R)
	=E_{k} \Omega^{(k)}_I(R),
\end{eqnarray}
in which
\begin{eqnarray}
	(T_N)_{IJ} (R) &=&-\sum_{A}\frac{1}{M_A} \vec{d}_{IJ} \cdot \vec{\nabla}_A -\sum_{A}\frac{1}{2M_A} \langle \Psi_I(r ; R)|\nabla^2_A|\Psi_J(r ; R)\rangle|_{(r)}, \\  
	(H_e)_{IJ} (R) &=&\langle \Psi_I(r ; R)|H_e (r,R)|\Psi_J(r ; R)\rangle|_{(r)},
\end{eqnarray}
with the derivative coupling vector $\vec{d}_{IJ}$ defined as
\begin{eqnarray}
\vec{d}_{IJ}=\langle \Psi_I(r ; R)|\vec{\nabla}_A|\Psi_J(r ; R)\rangle|_{(r)} .
\end{eqnarray}
Here $M_A$ represents the mass of nucleus $A$ and
$\langle \cdots \rangle|_{(r)}$ denotes an integration over $r$ when calculating the corresponding matrix elements.

$T_N$ and $H_e$ generally can couple different electronic states. The majority of quantum chemistry calculations work with the
``adiabatic'' representation, in which $\Psi^{adia}_I (r;R)$ are chosen as the eigenfunctions of $\hat{H}_e$.
This gives rise to a diagonal form of $H_e$, { {i.e., $(H_e)_{IJ}^{adia}(R)=E^e_I(R) \delta_{IJ}.$}}
In the region where the adiabatic wave functions vary slowly, 
the coupling between adiabatic electronic states through $T_N$ is relatively small and can be neglected safely.
Therefore, most quantum-chemical applications deal with a single electronic state; they are performed within the
adiabatic approximation.


However, accurate descriptions of many problems in
photochemistry, molecular spectroscopy, and advanced quantum control of polyatomic molecules need to account for
the coupling between a set of adiabatic states. 
The nonadiabatic coupling can be taken into account by evaluating the off-diagonal $T_N$ matrix elements 
for the targeted states 
and then transforming the Hamiltonian matrix into the ``diabatic'' representation by diagonalizing the nuclear kinetic operator, 
{ {i.e., $(T_N)_{IJ}(R)=0 ~,~ \forall ~ I\neq J.$
Importantly,}} the diabatic representation should maintain ``block diagonalization'', that is,
the decoupling of the targeted set of electronic states from the rest of the spectrum. 
In the general situation where a complete diagonalization of the kinetic energy operator is practically impossible,\cite{Mead82} one may minimize the off-diagonal $T_N$ matrix elements
to obtain ``quasidiabatic'' states, which feature a slow variance with respect 
to the nuclear coordinates and at the same time maintain the block diagonalization of
the electronic Hamiltonian. The off-diagonal matrix elements of $T_N$ between quasidiabatic states are small
and can be  neglected safely.

At conical intersections, the crossing points of two or more 
electronic states, the derivative couplings between adiabatic states diverge. 
Consequently, the use of adiabatic states and derivative couplings to construct the quasidiabatic representation is not tractable. 
Practical calculations often employ physically motivated schemes to obtain quasidiabatic states.
In the next subsection, 
we briefly recapitulate a quasidiabatic ansatz adapted for the equation-of-motion
coupled-cluster singles and doubles (EOM-CCSD) method. \cite{Ichino09}

\subsection{Quasidiabatization in the EOM-CCSD theory}

{ {The EOM-CCSD method \cite{Stanton93a,Nooijen95} acts on a CCSD \cite{Purvis82} reference state $|\Psi_{\text{CCSD}}\rangle=e^{\hat{T}}|\Phi_{\text{HF}}\rangle$
an excitation, ionization, or electron-attachment operator $\hat{R}_I$
to
obtain an excited, ionized, or electron-attached state $|\Psi_I^{R}\rangle=\hat{R}_I  e^{\hat{T}}|\Psi_{\text{HF}}\rangle$. 
As a non-hermitian theory, EOM-CCSD requires the left-hand wave function $\langle\Psi^L_I|=\langle \Phi_{\text{HF}}| \hat{L}_I e^{-\hat{T}}$
and the right-hand wave functions 
to satisfy the biorthogonal condition $\langle \Psi^L_I|\Psi^R_J\rangle=\delta_{IJ}$.}}
Suppose that the coupling of a set of electronic states $\{\Psi_I, \Psi_J, \cdots\}$
is important
for a certain range of molecular structures.
The central idea of a quasidiabatic ansatz is to have the electronic wave functions vary slowly
in this region 
and to retain the block diagonal structure for
the electronic Hamiltonian as much as possible, i.e., the targeted set of electronic states 
remain decoupled from the other electronic states through the electronic Hamiltonian. \cite{Pacher88}

The properties of the reference state $\Psi_{\text{ref}}$ differ substantially from
those of the targeted electronic states $\{\Psi_I, \Psi_J, \cdots\}$. In the regions where nonadiabatic couplings among the targeted
electronic states are significant, it is reasonable to assume that the reference state $\Psi_{\text{ref}}$ still varies slowly. In other words,
it is the parameters in the EOM operators $\hat{R}_I$ and $\hat{L}_I$ that vary rapidly.
Therefore, the EOM-CCSD quasidiabatic ansatz \cite{Ichino09} allows the wave function parameters for $\Psi_{\text{ref}}$ to fully relax
with respect to the variation of nuclear coordinates, but constrains the variance of the parameters in $\hat{R}_I$ and $\hat{L}_I$.

In this quasidiabatic scheme, the quasidiabatic EOM-CCSD wave functions are identical to the
adiabatic EOM-CCSD wave functions in the reference geometry. 
The wave function parameters for  $\Psi_{\text{ref}}$, including the Hartree-Fock orbital coefficients
and the CCSD cluster amplitudes, are allowed to fully relax with respect to the geometrical displacement.
In contrast, the parameters in the EOM operators $\hat{R}_I$ and $\hat{L}_I$ by construction do not respond
to the geometrical displacement. 
Therefore, the Taylor expansion of the coupling matrix element between two quasidiabatic states
$\Psi_I^{\text{EOM-CCSD-QD}}$ and $\Psi_J^{\text{EOM-CCSD-QD}}$ around the reference structure $R_0$
with respect to a nuclear displacement $q$ is given by
\begin{eqnarray}
(H_e)_{IJ}^{\text{qd}}(R) &=& (H_e)_{IJ}^{\text{qd}}(R_0)+\lambda_{IJ}(R_0) q +\cdots, \\
 (H_e)_{IJ}^{\text{qd}}(R_0)&=&0, \\
	\lambda_{IJ} (R_0) &=& \frac{\partial \langle \Phi_{\text{HF}}(R)|\hat{L} _I(R_0)e^{-\hat{T}(R)}\hat{H}_e(R)e^{\hat{T}(R)}\hat{R}_J(R_0)|\Phi_{\text{HF}}(R)\rangle}
	{\partial q}|_{R=R_0}. \label {eqdev}
\end{eqnarray}
Note that $\hat{R}_J$ and $\hat{L}_I$ in Eq. (\ref{eqdev}) are fixed to those in the reference geometry, $\hat{R}_J(R_0)$ and $\hat{L}_I(R_0)$. 
$\lambda_{IJ}$ can be rewritten as
\begin{eqnarray}
\lambda_{IJ} &=& \langle \Phi_{\text{HF}}|\hat{L}_I e^{-\hat{T}} \frac{\partial \hat{H}_e}{\partial q} e^{\hat{T}} \hat{R}_J |\Phi_{\text{HF}}\rangle \\
&+& \sum_p[(E_I-E_J)\langle \Phi_{\text{HF}} | \hat{L}_I \hat{R}_J |\Phi_{{p}}\rangle+ \langle \Phi_{\text{HF}}| \hat{\Theta} |\Phi_{{p}}\rangle ] \langle \Phi_{{p}}|\frac{\partial \hat{T}}{\partial q}|\Phi_{\text{HF}}\rangle,
\end{eqnarray}
in which
\begin{eqnarray}
\langle \Phi_{\text{HF}}|\hat{\Theta} |\Phi_{{p}}\rangle = \sum_q
\langle \Phi_{\text{HF}}| \hat{L}_I e^{-\hat{T}} \hat{H}_e e^{\hat{T}} |\Phi_{q}\rangle \langle \Phi_{q}| \hat{R}_J |\Phi_{{p}}\rangle,
\end{eqnarray}
and $\{\Phi_{p}, \Phi_{q}, \cdots\}$ represent singly and doubly excited determinants. 
$\lambda_{IJ}$ thus takes a form very similar to analytic EOM-CCSD gradients, except that $\hat{R}$ and $\hat{L}$ now belong to two different electronic states
and there is an additional contribution $(E_I-E_J)\langle \Phi_{\text{HF}} | \hat{L}_I \hat{R}_J |\Phi_{{p}}\rangle$.
In the evaluation of analytic EOM-CCSD gradients, the derivatives of the cluster amplitudes $\frac{\partial \hat{T}}{\partial q}$ are eliminated by using a set of Lagrange multipliers. \cite{Stanton93b} Using the same technique here, $\lambda_{IJ}$ can be written as
\begin{eqnarray}
\lambda_{IJ} &=& \langle \Phi_{\text{HF}}|\hat{L}_I e^{-\hat{T}}\frac{\partial \hat{H}_e}{\partial q} \hat{R}_J e^{\hat{T}}|\Phi_{\text{HF}}\rangle \nonumber\\
&+& \langle \Phi_{\text{HF}}|\hat{Z} e^{-\hat{T}} \frac{\partial \hat{H}_e}{\partial q} e^{\hat{T}}|\Phi_{\text{HF}}\rangle,
\end{eqnarray}
with the amplitudes in the de-excitation operator $\hat{Z}$ serving as the Lagrange multipliers for the derivatives of the cluster amplitudes
and determined by the linear equations
\begin{eqnarray}
\sum_q\langle \Phi_{\text{HF}} | \hat{Z} |\Phi_q\rangle \langle \Phi_q |e^{-\hat{T}}\hat{H}e^{\hat{T}} -E_{\text{CCSD}}| \Phi_p\rangle = - \langle \Phi_{\text{HF}} | \hat{\Theta} + (E_I-E_J) \hat{L}_I \hat{R}_J | \Phi_p\rangle. 
\end{eqnarray}
Therefore, $\lambda_{ij}$ can be evaluated using an analytic EOM-CCSD gradient program with minor modifications 
to use $\hat{R}$ and $\hat{L}$ of two different states and to include the additional term $(E_I-E_J)\langle \Phi_{\text{HF}} | \hat{L}_I \hat{R}_J |\Phi_{{p}}\rangle$
in the equations to determine $\hat{Z}$. 

\subsection{The treatment of orbital-relaxation effects in calculations of $\lambda_{IJ}$}

A subtle important issue lies in the treatment of orbital-relaxation effects. 
Analytic evaluation of EOM-CCSD gradients accounts for the orbital-relaxation effects through
 the Z-vector equations \cite{Handy84} based on the coupled-perturbed Hartree-Fock (CPHF) equations.~\cite{Gerrat68,Pople79}
While the CPHF equations uniquely determine the occupied-virtual and virtual-occupied blocks of the CPHF coefficients, 
the occupied-occupied and virtual-virtual blocks of CPHF coefficients
have some arbitrariness due to the invariance of the HF energy and wave function
with respect to rotations within the occupied or virtual subspace. 
The only conditions that the occupied-occupied and virtual-virtual blocks of the CPHF coefficients, $U^{\chi}_{ij}$ and $U^{\chi}_{ab}$, must satisfy are 
the orthonormal conditions
\begin{eqnarray}
	U^\chi_{ij}+U^{\chi\ast}_{ji}&=&-S^\chi_{ij}, \label{UIJ} \\
	U^\chi_{ab}+U^{\chi\ast}_{ba}&=&-S^\chi_{ab}, \label{UAB}
\end{eqnarray}
in which $S^{\chi}$ denotes the derivatives of the overlap matrix.

When an analytic-gradient calculation is invariant with respect to rotations within the occupied or virtual subspace, for example, an analytic all-electron EOM-CCSD gradient calculation, the use of any values for $U^{\chi}_{ij}$ and $U^{\chi}_{ab}$ satisfying Eqs. (\ref{UIJ}) and (\ref{UAB}) can obtain the same computed analytic gradients. 
In these calculations, one often uses the following simple choice for $U^\chi_{ij}$ and $U^\chi_{ab}$
\begin{eqnarray}
	U^\chi_{ij}&=&-\frac{1}{2}S^\chi_{ij}, \label{UIJ0} \\
	U^\chi_{ab}&=&-\frac{1}{2}S^\chi_{ab}. \label{UAB0}
\end{eqnarray}

On the other hand, when a calculation is based on a specific choice of orbitals,
the CPHF equations need to be solved for the corresponding orbitals. A prominent example is that 
efficient calculations of analytic CCSD(T) gradients need to use perturbed canonical orbitals, \cite{CCptgrad,CCptgradLee,Watts92,Watts93}
since the non-iterative form of the triples correction in CCSD(T) is based on canonical HF orbitals.
Another important example closely related to the present study is the EOM-CCSD calculations with the frozen-core approximation.
Since the definition of frozen-core orbitals is usually based on canonical HF orbitals, analytic evaluation of EOM-CCSD gradients with frozen-core approximation necessitates using perturbed canonical orbitals. 

The dependence of $\lambda_{IJ}$ on the choice of orbitals is distinctly different from that of analytic gradients.
$\lambda_{IJ}$ is not invariant with respect to orbital rotations.
The definition of $\lambda_{IJ}$ allows full relaxation of the molecular orbitals; the calculations of the orbital-relaxation contributions to $\lambda_{IJ}$
are still based on the same CPHF equations.  
However, since the EOM vectors are not allowed to relax, to maximize the block diagonalization of the targeted set of electronic states,
the relaxed orbitals should be chosen to be the most similar to the original orbitals. 
This dictates that the analytic calculations of $\lambda_{IJ}$ should be based on the ``least-motion orbitals'', \cite{Pacher91,Domcke97,Cave14}
the choice of orbitals that minimizes the variation of the orbitals with respect to the perturbation. 
We note that the definition of the least-motion orbitals is mathematically the same as that of the ``natural orbital connection'', \cite{Ruud95,Olsen95} which
fixes the orbital rotations by requiring two sets of orbitals to have maximum overlap. 

The mathematical condition for the least-motion orbitals within the CPHF equations
can be formulated by minimizing 
the norm of the CPHF coefficients in the occupied-occupied and virtual-virtual blocks
$\sum_{ij}|U^{\chi}_{ij}|^2+\sum_{ab}|U^{\chi}_{ab}|^2$. 
Interestingly, the minimization of $\sum_{ij}|U^{\chi}_{ij}|^2+\sum_{ab}|U^{\chi}_{ab}|^2$ together with
the orthonormal conditions in Eqs. (\ref{UIJ}) and (\ref{UAB}) gives exactly the simple conditions in Eqs. (\ref{UIJ0}) and (\ref{UAB0}).
Therefore, analytic evaluation of $\lambda_{IJ}$ should always use Eqs. (\ref{UIJ0}) and (\ref{UAB0}), no matter whether it is an all-electron or frozen-core calculation.
The use of perturbed canonical orbitals provides inaccurate results. 

A ``block diagonalization'' (BD) scheme \cite{Cave14,Cave16} has been developed to construct quasidiabatic EOM-CCSD states. 
The BD scheme is essentially the numerical-differentiation correspondence of the analytic scheme.
We emphasize that the formulation of the BD scheme is based on the least-motion orbitals. 
The BD calculations using least-motion orbitals have been shown to provide $\lambda_{IJ}$ values consistent with the analytic calculations.
In contrast, the use of canonical orbitals in the BD scheme has provided inaccurate results. \cite{Cave14}
This further supports the use of the conditions in Eqs. (\ref{UIJ0}) and (\ref{UAB0}) for the treatment of orbital relaxation in the analytic evaluation of $\lambda_{IJ}$.

\subsection{The EOM-CCSD derivative couplings}

The EOM-CCSD derivative coupling $d_{IJ}$ consists of two contributions 
\begin{eqnarray}
d_{IJ}&=&\langle \Phi_{\text{HF}}|\hat{L}_Ie^{-\hat{T}}\frac{\partial}{\partial q} e^{\hat{T}} \hat{R}_J|\Phi_{\text{HF}}\rangle = d_{IJ,\text{amp}}+d_{IJ,\text{orb}}.
\end{eqnarray}
The term $d_{IJ,\text{amp}}$ is obtained by differentiating the wavefunction parameters in $\hat{R}_J$ and $\hat{T}$. It can be written as \cite{Tajti09}
\begin{eqnarray}
d_{IJ,\text{amp}} &=& \frac{1}{E_J-E_I}[\langle \Phi_{\text{HF}}|\hat{L}_I e^{-\hat{T}} \frac{\partial \hat{H}_e}{\partial q} e^{\hat{T}} \hat{R}_J |\Phi_{\text{HF}}\rangle \\
&+& \sum_p\langle \Phi_{\text{HF}}| \hat{\Theta} |\Phi_{p}\rangle \langle \Phi_{p}|\frac{\partial \hat{T}}{\partial q}|\Phi_{\text{HF}}\rangle].
\end{eqnarray}
The term $d_{IJ,\text{orb}}$ arises from the derivatives of the second-quantized operators in $\hat{R}_J$ and $\hat{T}$
\begin{eqnarray}
d_{IJ,\text{orb}} &=& \sum_{rs}\langle \Phi_{\text{HF}}|\hat{L}_I e^{-\hat{T}} (U^q_{rs} + B^q_{rs}) a_r^\dag a_s e^{\hat{T}} \hat{R}_J |\Phi_{\text{HF}}\rangle\\
&=& \sum_{rs}(U^q_{rs} + B^q_{rs}) D^{\text{EOM-CCSD}}_{rs},\label{eq:orb}
\end{eqnarray}
in which the CPHF coefficients $U^q_{rs}$ account for the response of molecular orbital coefficients to displacement $q$, whereas $B^q_{rs}$, defined as
\begin{eqnarray}
B^q_{rs} = \sum_{\mu\nu}C^\ast_{\mu r}\langle \mu|\frac{\partial}{\partial q}|\nu\rangle C_{\nu s}
\end{eqnarray}
accounts for the response of the atom-centered atomic orbital basis functions.
Here $C_{\mu r}$ denotes the molecular orbital coefficients
\begin{eqnarray}
    |r\rangle = \sum_\mu C_{\mu r} |\mu\rangle,
\end{eqnarray}
and $D^{\text{EOM-CCSD}}_{rs}$ represents the unrelaxed EOM-CCSD one-particle density matrix
\begin{eqnarray}
    D^{\text{EOM-CCSD}}_{rs}=\langle \Phi_{\text{HF}}|\hat{L}_I e^{-\hat{T}} a_r^\dag a_s e^{\hat{T}} \hat{R}_J |\Phi_{\text{HF}}\rangle.
\end{eqnarray}
The terms $d_{IJ,\text{amp}}$ and $d_{IJ,\text{orb}}$ correspond to 
the so-called ``CI'' and ``CSF'' terms,\cite{Lengsfield84,Lischka04} respectively, in the derivative couplings of multiconfiguration self-consistent-field (MCSCF) or multireference configuration interaction (MRCI) method.

As Yarkony and collaborators pointed out,~\cite{Lengsfield84}
$d_{IJ,\text{orb}}$ in Eq. (\ref{eq:orb}) is not translationally invariant.
Specifically, $B^q_{rs}$ lacks translational invariance, i.e., 
\begin{eqnarray}
\sum_{q} B^{q}_{rs} \neq 0,
\end{eqnarray}
in which the sum runs over all nuclear coordinates in a molecule. 
Consequently, a rigid translation of the nuclei can yield a nonzero derivative coupling between electronic states, potentially introducing spurious electronic transitions in nonadiabatic dynamics.

This violation of translational invariance arises because conventional adiabatic electronic states account for the spatial translation of the electronic wavefunction but neglect the electronic momentum associated with the translational motion. A translationally consistent formulation must therefore include the Galilean covariance of the electronic state: when the nuclei and electron density translate together, the electronic wavefunction must acquire the corresponding momentum-dependent phase.
ETFs~\cite{1978thorsonTheoryPRA,1981delosTheoryRMPb,1994erreaCommonJPBAMOP,1998illescasClassicalPRL} supply this missing phase. Subotnik and co-workers have developed the formulation of traveling atomic orbitals (TAO)~\cite{2011fatehiAnalyticJCP,2012fatehiDerivativeJPCL,2023athavaleSurfaceJCP} to incorporate ETFs into the atomic orbital basis functions.
The TAO technique conveniently maintains translational invariance in the calculations of derivative couplings.
Incorporation of ETFs augments $\sum_{q} B^{q}_{rs}$ with an electronic momentum term
\begin{eqnarray}
G_{rs}
=\sum_{u=x,y,z}
\sum_{\mu\nu}C_{\mu r}^{\ast}
\left\langle \mu\left|
(\nabla_e)_u
\right|\nu\right\rangle
C_{\nu s}, \label{defG}
\end{eqnarray}
{ {in which ``u'' represents the three Cartesian components of the electronic coordinates. }}
For atom-centered basis functions, the electronic gradient in Eq. (\ref{defG}) is related to the sum of the nuclear-coordinate derivatives through
\begin{eqnarray}
    G_{rs}
    =
    -\sum_{\mu\nu}\sum_q
        C_{\mu r}^{\ast}
        \langle \mu|
        \frac{\partial}{\partial q}
        |\nu\rangle
        C_{\nu s}.
\end{eqnarray}
With the inclusion of $G_{rs}$, the translational sum rule is readily satisfied,
\begin{eqnarray}
    \sum_q B_{rs}^{q} + G_{rs} = 0.
\end{eqnarray}

On the other hand, the partitioning of $G_{rs}$ into a sum of $G_{rs}^{q}$ 
\begin{eqnarray}
    G_{rs}
    =
    \sum_q G_{rs}^{q},
\end{eqnarray}
with $G_{rs}^{q}$ being individual corrections
to the derivative couplings,
is not uniquely determined by the translational sum rule. \cite{2011fatehiAnalyticJCP}
$G_{rs}$ may be decomposed into a symmetric contribution and an antisymmetric contribution
\begin{eqnarray}
    G_{rs}
    =
    \sum_q (G_{rs}^{q,S}+G_{rs}^{q,A}).
    \end{eqnarray}
    The symmetric term $G_{rs}^{q,S}$ involves the derivatives of the atomic-orbital overlap integrals 
    \begin{eqnarray}
    G_{rs}^{q,S}=-\frac12 
        S^{q}_{rs}.
    \end{eqnarray}
    The antisymmetric term $G_{rs}^{q,A}$ can be written as
    \begin{eqnarray}
    G_{rs}^{q,A}=
        -\frac12 A^{q}_{rs},
\end{eqnarray}
with the antisymmetric derivative integrals defined as
\begin{eqnarray}
A^{q}_{rs}=\sum_{\mu\nu}C_{\mu r}^{\ast}
        A^{q}_{\mu\nu}
        C_{\nu s}~,~
    A^{q}_{\mu\nu}
    =
    \langle \mu|
    \frac{\partial}{\partial q}
    |\nu\rangle
    -
    \langle \nu|
    \frac{\partial}{\partial q}
    |\mu\rangle.
\end{eqnarray}
A straightforward partitioning scheme can be defined as
\begin{eqnarray}
    G_{rs}^{q}
    =G_{rs}^{q,S}+G_{rs}^{q,A}. \label{par1}
\end{eqnarray}
This choice of $G_{rs}^{q}$ exactly cancels $B_{rs}^{q}$. 
The corresponding expression for $d_{IJ,\text{orb}}$ reduces to
\begin{eqnarray}
    d_{IJ,\mathrm{orb}}
    &=&
    \sum_{rs}U^q_{rs}D^{\mathrm{EOM-CCSD}}_{rs}.\label{dij1}
\end{eqnarray}

On the other hand, note that the symmetric contribution is translational invariant
\begin{eqnarray}
    \sum_q G_{rs}^{q,S}=0.
\end{eqnarray}
This motivates a second partitioning scheme 
\begin{eqnarray}
    G_{rs}^{q}
    =G^{q,A}_{rs}.
\end{eqnarray}
$G_{rs}^{q}$ in this partitioning scheme cancels only the antisymmetric part in $B_{rs}^{q}$, leaving its symmetric part unchanged. 
Using the orthonormality condition of molecular orbitals, 
the corresponding expression for $d_{IJ,\text{orb}}$ becomes
\begin{eqnarray}
    d_{IJ,\mathrm{orb}}
    &=&
    \frac12
    \sum_{rs}
    \left(
    U^q_{rs}
    -
    U^{q\ast}_{sr}
    \right)
    D^{\mathrm{EOM-CCSD}}_{rs}. \label{dij2}
\end{eqnarray}
We emphasize that the schemes in both Eq. (\ref{dij1}) and Eq. (\ref{dij2}) are consistent with the translational sum rule.

\subsection{The relation between derivative couplings and quasidiabatic coupling constants}

$(E_J-E_I)d_{IJ,\text{amp}}$ is closely related to the quasidiabatic coupling constant $\lambda_{IJ}$
\begin{eqnarray}
(E_J-E_I)d_{IJ,\text{amp}} &=& \lambda_{IJ}+\lambda^\prime_{IJ}, \label{dlambda} \\ 
\lambda^\prime_{IJ} &=& (E_J-E_I)\sum_p \langle \Phi_{\text{HF}}|\hat{L}_I\hat{R}_J|\Phi_p\rangle \langle \Phi_{{p}}|\frac{\partial \hat{T}}{\partial q}|\Phi_{\text{HF}}\rangle. 
\end{eqnarray}
The numerical results have shown that $\lambda^\prime_{IJ}$ is a small contribution and
$\lambda_{IJ}$ and $(E_J-E_I)d_{IJ,\text{amp}}$ take similar values. 
Furthermore, note that 
\begin{eqnarray}
\lambda^\prime_{IJ} \approx -\lambda^\prime_{JI}. 
\end{eqnarray}
Therefore, the geometrical average of the quasidiabatic coupling constant $\sqrt{\lambda_{IJ} \lambda_{JI}}$ is expected to agree very closely with
$|E_J-E_I|\sqrt{d_{IJ, \text{amp}} d_{JI,\text{amp}}}$.
Meanwhile, $d_{IJ}$ has an additional contribution $d_{IJ,\text{orb}}$. 


The all-electron EOM-CCSD wave functions are invariant with respect to orbital rotations within the occupied and virtual spaces. The all-electron EOM-CCSD derivative couplings hence exhibit the same orbital invariance. Therefore, an all-electron EOM-CCSD calculation using the least-motion orbitals is expected to yield the same derivative couplings as the corresponding calculations using the canonical orbitals. 
As shown above in Eq. (\ref{dlambda}), the quasidiabatic coupling constant $\lambda_{IJ}$ is closely related to $(E_J-E_I)d_{IJ,\text{amp}}$. 
Since $\lambda_{IJ}$ is not orbital invariant, $d_{IJ,\text{amp}}$ alone is not orbital invariant. 
Therefore, $d_{IJ,\text{orb}}$ plays an essential role in ensuring orbital invariance of derivative couplings. 

A frozen-core EOM-CCSD calculation for derivative couplings using canonical orbitals is expected to yield slightly different results from the corresponding calculation using least-motion orbitals, because the canonical HF core orbitals differ slightly from the least-motion HF core orbitals. 

\section{Computational details} 

We modified the recent implementation of analytic relativistic exact-two-component (X2C) EOM-CCSD gradients \cite{Zhang23a} in the CFOUR program package \cite{CFOURfull,Matthews20a} to enable analytic calculations of quasidiabatic coupling $\lambda_{IJ}$ and derivative couplings $d_{IJ}$ at the X2C-EOM-CCSD level. The X2C Hamiltonian with atomic mean-field spin-orbit integrals (the X2CAMF scheme) based on the Dirac-Coulomb-Gaunt Hamiltonian \cite{Liu18,Zhang22} was used for all the calculations presented here. For comparison, we also carried out non-relativistic and spin-free X2C in its one-electron variant (SFX2C-1e) \cite{Dyall01,Liu09,Cheng11b} calculations using the same program by replacing the X2CAMF Hamiltonian integrals with nonrelativistic and SFX2C-1e Hamiltonian integrals, respectively.

To validate the implementation and demonstrate the dependence of the computed results on the choice of orbitals, we performed nonrelativistic EOM-CCSD calculations for quasidiabatic coupling constants and derivative couplings in two classic example molecules, BNB and NO$_2$. We calculated $\lambda_{IJ}$ and $(E_J-E_I)d_{IJ}$ with and without the frozen-core approximation using both perturbed canonical orbitals and least-motion orbitals. The computational results for $\lambda_{IJ}$ are compared with existing all-electron EOM-CCSD calculations using the analytic scheme \cite{Ichino09} and the corresponding calculations using the BD scheme. \cite{Cave14} We performed calculations for the $(E_J-E_I)d_{IJ}$ values based on both Eqs. (\ref{dij1}) and (\ref{dij2}). The DZP basis sets~\cite{1970dunningGaussianJCP} were used for all the calculations of BNB and NO$_2$.

In these benchmark studies, we compare the $\lambda_{IJ}$ and $(E_J-E_I)d_{IJ}$ values. The close correspondence between these two quantities follows naturally from the relation between the adiabatic and diabatic representations. \cite{Baer75} For a two-state system, the diabatic states are related to the adiabatic states through an orthogonal transformation parameterized by a mixing angle $\theta(q)$, \cite{Schuurman07a,Papas08}
\begin{equation}
\begin{pmatrix}
\Psi_1^{\rm dia}\\
\Psi_2^{\rm dia}
\end{pmatrix}
=
\begin{pmatrix}
\cos\theta(q) & \sin\theta(q)\\
-\sin\theta(q) & \cos\theta(q)
\end{pmatrix}
\begin{pmatrix}
\Psi_1^{\rm ad}\\
\Psi_2^{\rm ad}
\end{pmatrix}.
\end{equation}
Requiring the derivative coupling between the diabatic states to vanish gives
\begin{equation}
\frac{d\theta(q)}{dq}=d_{12}^{q}(q),
\end{equation}
where the sign depends on the convention adopted for the transformation and derivative coupling. Choosing a reference geometry $q_0$ in which the adiabatic and diabatic states coincide, $\theta(q_0)=0$, the off-diagonal diabatic potential is
\begin{equation}
V_{12}^{\rm dia}(q)
=
\frac{\Delta E(q)}{2}\sin[2\theta(q)],
\end{equation}
where $\Delta E(q)=E_2(q)-E_1(q)$. Differentiation at the reference geometry gives
\begin{equation}
\left|
\frac{\partial V_{12}^{\rm dia}}{\partial q}
\right|_{q_0}
=
\left|\Delta E(q_0)\right|
\left|d_{12}^{q}(q_0)\right|.
\end{equation}
Thus, when the derivative coupling and energy separation vary slowly over the relevant range of nuclear configurations, the diabatic interstate coupling is approximately linear, $V_{12}^{\rm dia}(q)\simeq\lambda_q(q-q_0)$, with
\begin{equation}
|\lambda_q|\simeq|\Delta E|\,|d_{12}^{q}|.
\end{equation}
In the present calculations, the derivative coupling is geometry dependent and the adopted representation is quasidiabatic rather than strictly diabatic, so the two quantities are not expected to be identical. Their close agreement nevertheless indicates that the quasidiabatic linear coupling provides an accurate representation of the interstate coupling encoded by the adiabatic derivative coupling.

To further demonstrate the usefulness of the present implementation, we carried out nonrelativistic, SFX2C-1e, and X2CAMF EOM-CCSD calculations for the quasidiabatic coupling constants between the $A^2\Pi$ and $B^2\Sigma^+$ or $C^2\Sigma^+$ states in laser-coolable linear triatomic molecules including CaOH, SrOH, YbOH, and RaOH. 
We used the same basis sets as in previous calculations~\cite{zhang21} to enable a direct comparison. The uncontracted cc-pCVQZ basis set for Ca~\cite{Hill17} and the uncontracted cc-pVQZ basis sets for O and H~\cite{Dunning89} were used for the calculations of CaOH. The uncontracted cc-pwCVTZ basis set for Sr,~\cite{Hill17} the uncontracted cc-pVTZ basis set for Yb,~\cite{Lu16} and the uncontracted cc-pVTZ basis sets for O and H were used for calculations of SrOH and YbOH. The uncontracted ANO-RCC basis set for Ra~\cite{Roos04a} and the uncontracted cc-pVTZ basis sets for O and H were used for RaOH. To study the basis-set convergence of computed quasidiabatic coupling constants, the uncontracted triple-, quadruple-, and quintuple-zeta basis sets of Ra as constructed in Ref.~\onlinecite{Zhang23b} were used for calculations of RaOH, together with the uncontracted aug-cc-pVTZ, aug-cc-pVQZ, and aug-cc-pV5Z basis sets for O and H.~\cite{Kendall92} To demonstrate the efficacy of the frozen-core calculations of $\lambda_{IJ}$ using least-motion orbitals, we performed calculations for CaOH, SrOH, YbOH, and RaOH with 12, 20, 48, and 70 frozen-core electrons, respectively. 

\section{Results and Discussion} \label{sec:comp}

\subsection{Orbital dependence of derivative couplings}

The all-electron EOM-CCSD derivative couplings are invariant with respect to orbital rotation within the occupied and virtual spaces. As shown in Table \ref{d-orb}, the computational results obtained with the inclusion of both $d_{IJ,\text{amp}}$ and $d_{IJ,\text{orb}}$ exhibit this important basic property; the results obtained using the least-motion orbitals agree perfectly with those obtained using canonical orbitals. 
This orbital invariance holds for both versions of $d_{IJ,\text{orb}}$ in Eq. (\ref{dij1}) and Eq. (\ref{dij2}).
The derivative couplings obtained using Eq. (\ref{dij1}) and Eq. (\ref{dij2}) are very similar to each other.
As shown in Tables \ref{d-orb} and \ref{d-fc}, the differences in the individual values of $|(E_X-E_A)d_{AX}|$ and $|(E_A-E_X)d_{XA}|$ calculated using these two schemes
are consistently less than 2\% of the total values. The $|(E_A-E_X)|\sqrt{d_{AX}d_{XA}}$ values obtained using these two schemes differ only by around 1 cm$^{-1}$.

$d_{IJ,\text{orb}}$ makes important contributions in the calculations using canonical orbitals. 
The canonical-orbital results without the inclusion of $d_{IJ,\text{orb}}$ amount to only a tenth of the total value for BNB. The contributions from $d_{IJ,\text{orb}}$ are smaller in the calculations using least-motion orbitals. Nevertheless, it is essential to include $d_{IJ,\text{orb}}$ to ensure orbital invariance of the all-electron EOM-CCSD results. 


\begin{table}
\caption{The $(E_J-E_I)d_{IJ}$ values (cm$^{-1}$) between the $\widetilde{X}^2\Sigma^+$ and $\widetilde{A}^2\Sigma^+$ states of BNB along the $\sigma_u^+$ mode.
``without $d_{IJ,\text{orb}}$'' refers to the neglect of $d_{IJ,\text{orb}}$.
``Eq. (\ref{dij1})'' and ``Eq. (\ref{dij2})'' refer to the use of Eq. (\ref{dij1}) and Eq. (\ref{dij2}), respectively, to evaluate
$d_{IJ,\text{orb}}$.}
\begin{tabular}{ccccccc}
\hline
  \hline
                 & \multicolumn{3}{c}{Least-motion orbitals} & \multicolumn{3}{c}{Canonical orbitals} \\
                 \hline
      BNB  & without $d_{IJ,\text{orb}}$ & Eq. (\ref{dij1}) & Eq. (\ref{dij2}) & without $d_{IJ,\text{orb}}$ & Eq. (\ref{dij1}) 
      & Eq.(\ref{dij2}) \\
$|(E_X-E_A)d_{AX}|$                 &   2678   &   2640   &   2698   &   204   &   2640   &   2698   \\
$|(E_A-E_X)d_{XA}|$                 &   2689   &   2732   &   2674   &   256   &   2732   &   2674   \\
$|(E_A-E_X)|\sqrt{d_{AX}d_{XA}}$    &   2684   &   2685   &   2686   &   229   &   2685   &   2686   \\
   \hline
 \hline
\end{tabular}
\label{d-orb}
\end{table}

The frozen-core approximation can produce reliable derivative couplings. When using canonical orbitals, the frozen-core approximation increases the $|(E_A-E_X)|\sqrt{d_{AX}d_{XA}}$ value in BNB by 3 cm$^{-1}$ and that in NO$_2$ by less than 1 cm$^{-1}$, as shown in Table \ref{d-fc}. Since the core orbitals obtained using the least-motion scheme differ slightly from those obtained based on the canonical orbitals, the frozen-core calculations using the least-motion orbitals and canonical orbitals show minor differences. 

\begin{table}
\caption{The $|(E_J-E_I)|\sqrt{d_{IJ}d_{JI}}$ values (cm$^{-1}$) between $\widetilde{X}^2\Sigma^+$ and $\widetilde{A}^2\Sigma^+$ of BNB along the $\sigma_u^+$ mode and those between $^2A_1$ and $^2B_2$ of NO$_2$ along the $1b_2$ mode.
``ae'' and ``fc'' denote all-electron and frozen-core calculations, respectively.
``without $d_{IJ,\text{orb}}$'' refers to the neglect of $d_{IJ,\text{orb}}$.
``Eq. (\ref{dij1})'' and ``Eq. (\ref{dij2})'' refer to the use of Eq. (\ref{dij1}) and Eq. (\ref{dij2}), respectively, to evaluate
$d_{IJ,\text{orb}}$.}
\begin{tabular}{cccccccc}
\hline
  \hline
 & & \multicolumn{3}{c}{Least-motion orbitals} & \multicolumn{3}{c}{Canonical orbitals} \\
                 \hline
\multicolumn{2}{c}{$|(E_A-E_X)|\sqrt{d_{AX}d_{XA}}$}      &     without $d_{IJ,\text{orb}}$      &    Eq. (\ref{dij1}) &  Eq. (\ref{dij2})    &      without $d_{IJ,\text{orb}}$  &    Eq. (\ref{dij1}) &  Eq. (\ref{dij2})     \\
BNB    & ae    &      2684   &  2685   & 2686 &      229 &   2685     &   2686   \\
       & fc    &      2687   &  2688   & 2689 &      216 &   2688     &   2687   \\
NO$_2$ & ae    &      635    &  634    & 635  &      823 &    634     &   635    \\
       & fc    &      636    &  635    & 636  &      823 &    634     &   635    \\    
   \hline
 \hline
 \label{d-fc}
\end{tabular}
\label{tab-constants}
\end{table}

\subsection{Benchmark studies on the choice of orbitals for quasidiabatic coupling constants} \label{bms}

As shown in Table \ref{lambda-orb}, the computed quasidiabatic coupling constants for the BNB and NO$_2$ molecules using least-motion orbitals are consistent with the computed derivative couplings, namely, the $\sqrt{\lambda_{IJ}\lambda_{JI}}$ values agree closely with the $|(E_J-E_I)|\sqrt{d_{IJ}d_{JI}}$ values. However, the $\lambda_{IJ}$ values in BNB calculated using canonical orbitals are an order of magnitude smaller than those obtained using least-motion orbitals. In the case of NO$_2$, the results obtained using the canonical orbitals are around 25\% larger than those obtained using the least-motion orbitals. These results produced using the analytic scheme agree closely with those calculated using the numerical scheme in Ref. \onlinecite{Cave14}. This close agreement validates the present implementation. 

The use of least-motion orbitals is consistent with the physical concept underlying the quasidiabatic scheme and produces results consistent with the derivative couplings. Therefore, the dramatic difference between the results obtained using canonical orbitals and those using least-motion orbitals indicates that the use of canonical orbitals produces unreliable results for quasidiabatic coupling constants. It thus can be safely concluded that it is necessary to use least-motion orbitals for calculations of quasidiabatic coupling constants.

\begin{table}
\caption{The linear quasidiabatic coupling constants (cm$^{-1}$) between the $\widetilde{X}^2\Sigma^+$ and $\widetilde{A}^2\Sigma^+$ states of BNB along the $\sigma_u^+$ mode and those between the $^2A_1$ and $^2B_2$ states of NO$_2$ along the $1b_2$ mode. ``Analytic'' represents the present calculations. ``BD'' represents the numerical calculations using the block diagonalization scheme in Ref.~\onlinecite{Cave14}. 
``ae'' and ``fc'' denote all-electron and frozen-core calculations, respectively. }
\begin{tabular}{cccc}
\hline
  \hline
                 & \multicolumn{2}{c}{Analytic} & BD \\
                 \hline
      BNB        &   ~ ~ ~   ae ~ ~ ~     &  ~ ~ ~   fc  ~ ~ ~    &  ~ ~ ~     ae ~ ~ ~  \\
 least motion    &      2684    &   2687     &      2684             \\
 canonical       &       225    &    214     &      199             \\
 \hline
       NO$_2$    &       ~ ~ ~   ae ~ ~ ~     &  ~ ~ ~   fc  ~ ~ ~  &       ae   \\
 least motion    &      638     &     639    &      638             \\
 canonical       &      813      &    813     &      834             \\
   \hline
 \hline
\end{tabular}
\label{lambda-orb}
\end{table}

Consistent with the expectation, the frozen-core calculations yield results in close agreement with the all-electron calculations. The frozen-core approximation increases the quasidiabatic coupling constants by only 3 cm$^{-1}$ and 1 cm$^{-1}$ in BNB and NO$_2$, respectively. Therefore, frozen-core calculations can provide reliable quasidiabatic coupling constants, as long as the least-motion orbitals are used.

\subsection{Calculations for laser-coolable linear triatomic molecules} \label{lcms}

The direct laser cooling for linear triatomic molecules \cite{Vilas22,Lasner25} uses the transition between the electronic ground X$^2\Sigma^+$ state and the lowest excited electronic state A$^2\Pi_{1/2}$
as the main optical cycling transition. The nonadiabatic coupling between the A$^2\Pi_{1/2}$ state and the second $^2\Sigma^+$ state (the B$^2\Sigma^+$ states in CaOH, SrOH, or YbOH, or the C$^2\Sigma^+$ state in RaOH) can borrow intensity for the nominally forbidden transitions from the vibrational ground state of A$^2\Pi_{1/2}$ to the excited vibrational states of X$^2\Sigma^+$ involving an odd quantum number of the bending mode. \cite{zhang21,Zhang23}
This intensity-borrowing mechanism plays a critical role in determining the number of repumping lasers and hence the complexity of the direct laser cooling
for these molecules. 
The intensity for these nominally forbidden transitions is directly proportional to the square of the nonadiabatic coupling matrix elements between the A$^2\Pi$ and B$^2\Sigma^+$ or C$^2\Sigma^+$ states. 

We have performed scalar-relativistic SFX2C-1e EOM-CCSD calculations for the quasidiabatic coupling constants in CaOH, SrOH, and YbOH and obtained computed branching fractions that compare favorably with the measurement. \cite{zhang21} We have also predicted that the corresponding nonadiabatic coupling strength in RaOH is considerably lower than that in CaOH, YbOH, and SrOH. \cite{Zhang23} This contributes to the fewer repumping lasers needed for laser cooling of RaOH. The laser coolability, together with the high sensitivity to both electron electric dipole moment (eEDM) and nuclear Schiff moment (NSM), renders RaOH a promising candidate for searches of new physics beyond the Standard Model. \cite{Gaul20,GarciaRuiz20,zhang21a,Chen24,Conn26}

We emphasize here that, as shown in Table \ref{tab-lcm1}, the scalar-relativistic effects are important for heavy-atom-containing molecules. While the non-relativistic result for CaOH agrees well with the SFX2C-1e results, the scalar-relativistic corrections amount to 14\% and 26\% of the total values for SrOH and YbOH, respectively. Furthermore, the nonrelativistic quasidiabatic coupling constant in RaOH is actually larger than those in CaOH, SrOH, and YbOH. Relativistic effects lead to a value one order of magnitude smaller, signaling a cancellation of contributions to this quantity.  

\begin{table}
\caption{EOM-CCSD linear quasidiabatic coupling constants (cm$^{-1}$) between the ${A}^2\Pi$ and ${B}^2\Sigma^+$ or $C^2\Sigma^+$ states of CaOH, SrOH, YbOH, and RaOH
along the bending mode. The two numbers in the X2CAMF column represent the coupling with A$^2\Pi_{1/2}$ and A$^2\Pi_{3/2}$, respectively.}
\begin{tabular}{cccc}
\hline
  \hline
  
                 &   ~ ~ ~   nonrelativistic ~ ~ ~     &  ~ ~ ~   SFX2C-1e  ~ ~ ~    &  ~ ~ ~     X2CAMF ~ ~ ~  \\
                 \hline
      CaOH        &      121               &            124              &            123, 122           \\
      SrOH        &       79               &             90              &             89, 84           \\
      YbOH        &         99             &             125              &            131, 114           \\
      RaOH        &        191             &              14             &               1, 16          \\
   \hline
 \hline
\end{tabular}
\label{tab-lcm1}
\end{table}

A remaining question is about the spin-orbit contributions to the nonadiabatic coupling matrix elements. Spin-orbit coupling plays a minor role in the calculations for CaOH, SrOH, and YbOH. As shown in Table \ref{tab-lcm1}, the SFX2C-1e and X2CAMF calculations provide very similar results for CaOH, SrOH, and YbOH. However, the X2CAMF result for the quasidiabatic coupling constant for the coupling between the A$^2\Pi_{1/2}$ state and the C$^2\Sigma^+$ state in RaOH amounts to only 1 cm$^{-1}$, an order of magnitude smaller than the corresponding scalar-relativistic SFX2C-1e value. These quasidiabatic coupling constants between ${A}^2\Pi$ and ${B}^2\Sigma^+$ or $C^2\Sigma^+$ states critically depend on the composition of the open-shell orbitals in these excited states. 
The mixture of Ra $6d$ and $7p$ orbitals is sensitive to the basis sets; larger basis sets favor the $6d$ components over the $7p$ components. The uncontracted ANO-RCC basis set for Ra used here is of quadruple-zeta quality and the cc-pVTZ basis sets for O and H are of triple-zeta quality. Although these are reasonably large basis sets, the mismatch in the quality of the basis sets might result in an unbalanced treatment. 

\begin{table}
\caption{EOM-CCSD linear quasidiabatic coupling constants (cm$^{-1}$) between the ${A}^2\Pi$ and $C^2\Sigma^+$ states of RaOH along the bending mode. The two numbers in the X2CAMF column represent the coupling with A$^2\Pi_{1/2}$ and A$^2\Pi_{3/2}$, respectively.
}
\begin{tabular}{cccc}
\hline
  \hline
  
          &    ~ ~ ~   SFX2C-1e  ~ ~ ~    &  ~ ~ ~     X2CAMF ~ ~ ~  \\
                 \hline
   TZ     &                25             &            9, 31           \\
   QZ     &                35             &             19, 11           \\
   5Z     &                43             &      27, 67         \\  
   \hline
 \hline
\end{tabular}
\label{tab-lcm2}
\end{table}

To approach the basis-set-limit values for the quasidiabatic coupling constants in RaOH, we have performed calculations using systematically enlarged basis sets and summarized the results in Table \ref{tab-lcm2}. The scalar-relativistic SFX2C-1e results show a smooth variation along this series of basis sets. The computed values increase with the cardinal number of the basis sets. The basis-set-limit value lies around 50 cm$^{-1}$. In the presence of spin-orbit coupling, the X2CAMF quasidiabatic coupling constants between A$^2\Pi_{1/2}$ and C$^2\Sigma^+$ are around a factor of two smaller than the SFX2C-1e values. Similar to the SFX2C-1e results, they also increase with the size of the basis sets. 

On the other hand, the X2CAMF quasidiabatic coupling constants between A$^2\Pi_{3/2}$ and C$^2\Sigma^+$ show a discontinuity; the QZ value of 11 cm$^{-1}$ is much smaller than the TZ value of 31 cm$^{-1}$ and the 5Z value of 67 cm$^{-1}$. Close inspection of the wave functions shows that the B$^2\Delta_{3/2}$ state is accidentally degenerate with the A$^2\Pi_{3/2}$ state at the X2CAMF-EOM-CCSD/QZ level of theory. The mixing of the A$^2\Pi_{3/2}$ state with the B$^2\Delta_{3/2}$ state gives rise to the small quasidiabatic coupling constant. Since the wave function composition obtained using 5Z basis sets is similar to that of the TZ results, the small QZ value appears to be an artifact. Therefore, the quasidiabatic coupling constant between A$^2\Pi_{3/2}$ and C$^2\Sigma^+$ takes a value of around 70 cm$^{-1}$. The significant difference between the A$^2\Pi_{1/2}$-C$^2\Sigma^+$ and A$^2\Pi_{3/2}$-C$^2\Sigma^+$ coupling constants underlies the importance of spin-orbit contributions. 

\section{Summary and Outlook} \label{sec:outlook}

We report analytic calculations of nonadiabatic coupling parameters, including quasidiabatic coupling constants and derivative couplings, with the relativistic exact-two-component equation-of-motion coupled-cluster singles and doubles (X2C-EOM-CCSD) method. We clarify the orbital dependence of the computed nonadiabatic coupling constants. Importantly, the calculations of quasidiabatic coupling constants necessitate the use of least-motion orbitals. The orbital-relaxation contribution to the derivatives of second-quantized operators is also shown to be essential to ensure orbital invariance of all-electron EOM-CCSD derivative couplings. 

Future method-development efforts will focus on an implementation using Cholesky decomposition to enhance the efficiency and the applicability of analytic X2C-EOM-CCSD gradients and nonadiabatic coupling parameters. Future computational studies of RaOH will focus on improving multi-state vibronic simulations using potential energy surfaces and nonadiabatic coupling matrix elements computed with spin-orbit coupling, aiming
to improve the accuracy of the computed branching fractions relevant to the determination of repumping lasers required for laser cooling of this molecule. 

\section{Supporting Information}


\section*{Acknowledgments}

The paper is dedicated to the memory of David R. Yarkony (Baltimore). 
One of the authors (L. C) is forever indebted to David for his mentorship and support. 

The authors thank Anna I. Krylov (Los Angeles) and Jürgen Gauss (Mainz) for helpful discussions on the translational invariance of derivative couplings and the concept of natural orbital connection.
One of the authors (L. C.) is grateful to John F. Stanton (Gainesville) for helpful discussions on the relation between EOM-CCSD derivative couplings and quasidiabatic coupling constants.
The authors thank Francesco Evangelista (Atlanta) for stimulating discussions on analytic evaluation of derivative couplings. 

The work has been supported by the National Science Foundation, under Grant No. PHY-2309253. 




\section*{Declaration of interest statement}

The authors report that there are no competing interests to declare.

\newpage  

\clearpage

\bibliography{reference0,reference1,ref-laser-cooling}

\bibliographystyle{rsc}

\clearpage

\end{document}